\pdfoutput=1
\documentclass[11pt]{article}
\usepackage[preprint]{acl}
\usepackage[T1]{fontenc}
\usepackage[utf8]{inputenc}
\usepackage{times,latexsym,microtype,inconsolata}
\usepackage{amsmath,amssymb,graphicx,booktabs,tabularx,array,multirow}
\usepackage{xcolor,enumitem}
\definecolor{srcblue}{HTML}{3D6DB3}\definecolor{srcorange}{HTML}{DE8427}\definecolor{srcgreen}{HTML}{479A55}\definecolor{srcpurple}{HTML}{8559B5}
\newcolumntype{Y}{>{\raggedright\arraybackslash}X}
\usepackage{url}

\newcommand{\Sh}{S}
\newcommand{\amAccepted}{27}
\newcommand{\amCells}{160}
\newcommand{\amExecutions}{856}
\newcommand{\amFoOther}{15.3}
\newcommand{\amPairs}{119}
\newcommand{\amParents}{12}
\newcommand{\amProposals}{100}
\newcommand{\amT}{\ensuremath{+1.5}}
\newcommand{\amTHi}{\ensuremath{+9.9}}
\newcommand{\amTLo}{\ensuremath{-6.9}}
\newcommand{\ffTarget}{0.0}
\newcommand{\ffTargetHi}{\ensuremath{+6.3}}
\newcommand{\ffTargetLo}{\ensuremath{-5.1}}
\newcommand{\ffTransfer}{\ensuremath{+0.8}}
\newcommand{\ffTransferCells}{533}
\newcommand{\ffTransferHi}{\ensuremath{+4.7}}
\newcommand{\ffTransferLo}{\ensuremath{-2.0}}
\newcommand{\gepaRuns}{27}
\newcommand{\grAccN}{29}
\newcommand{\grChangedFresh}{32}
\newcommand{\lbAccepted}{24}
\newcommand{\lbAllChild}{42}
\newcommand{\lbAllParent}{39}
\newcommand{\lbArchRise}{17.8}
\newcommand{\lbArchRiseHi}{22.5}
\newcommand{\lbArchRiseLo}{12.6}
\newcommand{\lbCases}{154}
\newcommand{\lbChanged}{45}
\newcommand{\lbExecutions}{744}
\newcommand{\lbParents}{19}
\newcommand{\lbProposals}{65}
\newcommand{\lbRise}{12.5}
\newcommand{\lbShare}{83}
\newcommand{\litPapers}{30}
\newcommand{\ncFailParent}{45.2}
\newcommand{\ncValParent}{42.5}
\newcommand{\nsDiff}{\ensuremath{+2.9}}
\newcommand{\nsDiffHi}{\ensuremath{+7.2}}
\newcommand{\nsDiffLo}{\ensuremath{-2.3}}
\newcommand{\paDiff}{\ensuremath{-1.6}}
\newcommand{\plAcc}{49}
\newcommand{\plParent}{19}
\newcommand{\plRej}{22}
\newcommand{\poolCombTrain}{\ensuremath{+5.3}}
\newcommand{\poolCombTrainShare}{56}
\newcommand{\poolCombVal}{\ensuremath{-1.3}}
\newcommand{\poolCombValShare}{92}
\newcommand{\ppT}{\ensuremath{+1.3}}
\newcommand{\ppTHi}{\ensuremath{+4.2}}
\newcommand{\ppTLo}{\ensuremath{-1.3}}
\newcommand{\puAccepted}{55}
\newcommand{\puAllChild}{55}
\newcommand{\puAllParent}{58}
\newcommand{\puArchRise}{20.6}
\newcommand{\puArchRiseHi}{26.4}
\newcommand{\puArchRiseLo}{13.3}
\newcommand{\puCases}{174}
\newcommand{\puChanged}{37}
\newcommand{\puExecutions}{1,670}
\newcommand{\puParents}{27}
\newcommand{\puProposals}{160}
\newcommand{\puRise}{18.6}
\newcommand{\reAccArchChild}{73.5}
\newcommand{\reAccArchParent}{19.8}
\newcommand{\reAccFreshOwner}{65.6}
\newcommand{\reArchParent}{27.6}
\newcommand{\reCells}{106}
\newcommand{\reFreshAllD}{14.7}
\newcommand{\reFreshAllDHi}{22.8}
\newcommand{\reFreshAllDLo}{4.2}
\newcommand{\reFreshParent}{45.1}
\newcommand{\reGeneric}{7.0}
\newcommand{\reParents}{20}
\newcommand{\rePres}{\ensuremath{+2.4}}
\newcommand{\rePresHi}{\ensuremath{+5.1}}
\newcommand{\rePresLo}{\ensuremath{-0.8}}
\newcommand{\reProposals}{83}
\newcommand{\reRerun}{17.5}
\newcommand{\reSiblingParents}{18}
\newcommand{\reT}{\ensuremath{+2.2}}
\newcommand{\reTHi}{\ensuremath{+8.2}}
\newcommand{\reTLo}{\ensuremath{-5.7}}
\newcommand{\revDgmSmallGap}{\ensuremath{-1.0}}
\newcommand{\revTwoGepaAllLower}{-62.4}
\newcommand{\revTwoGepaAllUpper}{14.0}
\newcommand{\revTwoGepaBoundAccepted}{401}
\newcommand{\revTwoGepaBoundRejected}{1,301}
\newcommand{\revTwoGepaEligible}{1,702}
\newcommand{\revTwoGepaEligibleAcceptedShown}{73.3}
\newcommand{\revTwoGepaEligibleAllShown}{19.3}
\newcommand{\revTwoGepaEligibleRejectedShown}{2.7}
\newcommand{\revTwoGepaRejectedLower}{-97.3}
\newcommand{\revTwoGepaRejectedUpper}{2.7}
\newcommand{\revTwoGepaSelectedD}{50.9}
\newcommand{\rnAllChild}{42}
\newcommand{\rnAllChildHi}{53}
\newcommand{\rnAllChildLo}{30}
\newcommand{\rnAllParent}{31}
\newcommand{\rnAllParentHi}{41}
\newcommand{\rnAllParentLo}{21}
\newcommand{\rnGateDiff}{24}
\newcommand{\rnGateDiffHi}{40}
\newcommand{\rnGateDiffLo}{7}
\newcommand{\rnParentAcc}{52}
\newcommand{\rnParentAccHi}{67}
\newcommand{\rnParentAccLo}{35}
\newcommand{\rnShare}{0.43}
\newcommand{\rpMde}{3.5}
\newcommand{\rpT}{\ensuremath{+1.0}}
\newcommand{\rpTHi}{\ensuremath{+3.7}}
\newcommand{\rpTLo}{\ensuremath{-1.2}}
\newcommand{\rtExpDiff}{5.0}
\newcommand{\rtExpDiffHi}{\ensuremath{+10.0}}
\newcommand{\rtExpDiffLo}{\ensuremath{+0.6}}
\newcommand{\rvBothHi}{\ensuremath{+12.7}}
\newcommand{\rvBothLo}{\ensuremath{-1.2}}
\newcommand{\rvGateAcc}{76}
\newcommand{\rvGateAccHi}{87}
\newcommand{\rvGateAccLo}{60}
\newcommand{\rvItems}{52}
\newcommand{\rvSeedTrain}{\ensuremath{+19.2}}
\newcommand{\rvSeedVal}{\ensuremath{+2.8}}
\newcommand{\rxAccGainHi}{\ensuremath{+35.9}}
\newcommand{\rxAccGainLo}{\ensuremath{+8.3}}
\newcommand{\shIfmHi}{80}
\newcommand{\shIfmLo}{23}
\newcommand{\shLbHi}{134}
\newcommand{\shLbLo}{55}
\newcommand{\shPuHi}{152}
\newcommand{\shPuLo}{70}
\newcommand{\sqBetween}{12.0}
\newcommand{\sqBetweenCases}{221}
\newcommand{\sqBetweenHi}{16.3}
\newcommand{\sqBetweenLo}{8.1}
\newcommand{\sqEdits}{1,008}
\newcommand{\sqExecutions}{11,391}
\newcommand{\sqFailPairs}{124}
\newcommand{\sqFirstLevel}{26.5}
\newcommand{\sqGChildLevel}{46.2}
\newcommand{\sqGPass}{\ensuremath{+3.5}}
\newcommand{\sqGPassChildLevel}{90.3}
\newcommand{\sqGPassHi}{\ensuremath{+6.5}}
\newcommand{\sqGPassLo}{\ensuremath{+0.5}}
\newcommand{\sqGPassSibLevel}{86.8}
\newcommand{\sqGPassSibVsParent}{\ensuremath{-4.9}}
\newcommand{\sqGPassSibVsParentHi}{\ensuremath{-2.1}}
\newcommand{\sqGPassSibVsParentLo}{\ensuremath{-7.8}}
\newcommand{\sqGRuleChild}{36}
\newcommand{\sqGRuleChildHi}{43}
\newcommand{\sqGRuleChildLo}{29}
\newcommand{\sqGSibGain}{\ensuremath{+3.8}}
\newcommand{\sqGSibGainHi}{\ensuremath{+7.5}}
\newcommand{\sqGSibGainLo}{\ensuremath{-0.1}}
\newcommand{\sqGSibLevel}{46.2}
\newcommand{\sqGT}{0.0}
\newcommand{\sqGTHi}{\ensuremath{+2.6}}
\newcommand{\sqGTLo}{\ensuremath{-2.6}}
\newcommand{\sqMinibatches}{84}
\newcommand{\sqParents}{28}
\newcommand{\sqParseShare}{1.7}
\newcommand{\sqPassPairs}{128}
\newcommand{\sqPassRerunLevel}{91.7}
\newcommand{\sqQChildLevel}{44.5}
\newcommand{\sqQPass}{\ensuremath{+2.2}}
\newcommand{\sqQPassChildLevel}{89.8}
\newcommand{\sqQPassHi}{\ensuremath{+4.4}}
\newcommand{\sqQPassLo}{\ensuremath{-0.1}}
\newcommand{\sqQPassSibLevel}{87.6}
\newcommand{\sqQPassSibVsParent}{\ensuremath{-4.1}}
\newcommand{\sqQPassSibVsParentHi}{\ensuremath{-1.0}}
\newcommand{\sqQPassSibVsParentLo}{\ensuremath{-7.1}}
\newcommand{\sqQRuleChild}{33}
\newcommand{\sqQRuleChildHi}{41}
\newcommand{\sqQRuleChildLo}{26}
\newcommand{\sqQSibGain}{\ensuremath{+1.1}}
\newcommand{\sqQSibGainHi}{\ensuremath{+4.4}}
\newcommand{\sqQSibGainLo}{\ensuremath{-2.4}}
\newcommand{\sqQSibLevel}{43.5}
\newcommand{\sqQT}{\ensuremath{+1.0}}
\newcommand{\sqQTHi}{\ensuremath{+3.4}}
\newcommand{\sqQTLo}{\ensuremath{-1.3}}
\newcommand{\sqRerunLevel}{42.4}
\newcommand{\sqRise}{15.9}
\newcommand{\sqRiseHi}{21.0}
\newcommand{\sqRiseLo}{11.0}
\newcommand{\sqRuleParent}{33}
\newcommand{\sqRuleParentHi}{41}
\newcommand{\sqRuleParentLo}{25}
\newcommand{\srChildGain}{11.5}
\newcommand{\srSibGain}{6.5}
\newcommand{\srT}{5.0}
\newcommand{\srTHi}{\ensuremath{+9.2}}
\newcommand{\srTLo}{\ensuremath{+1.6}}
\newcommand{\twArchTHi}{\ensuremath{+13.3}}
\newcommand{\twArchTLo}{\ensuremath{-10.5}}
\newcommand{\twFfHi}{\ensuremath{+14.6}}
\newcommand{\twFfLo}{\ensuremath{-2.3}}
\newcommand{\twRiseHi}{\ensuremath{+20.0}}
\newcommand{\twRiseLo}{\ensuremath{+4.2}}
\newcommand{\twSibHi}{\ensuremath{+16.4}}
\newcommand{\twSibLo}{\ensuremath{-1.1}}
\newcommand{\vfFb}{\ensuremath{-0.5}}
\newcommand{\vfFf}{\ensuremath{-1.7}}
\newcommand{\wdCases}{189}
\newcommand{\wdChild}{51.0}
\newcommand{\wdFailed}{27.0}
\newcommand{\wdOther}{37.9}
\newcommand{\wdRerun}{10.8}
\newcommand{\wdRerunHi}{\ensuremath{+15.2}}
\newcommand{\wdRerunLo}{\ensuremath{+6.5}}
\newcommand{\wdShare}{45}
\newcommand{\wdSib}{9.3}
\newcommand{\wdSibHi}{\ensuremath{+15.4}}
\newcommand{\wdSibLevel}{47.1}
\newcommand{\wdSibLo}{\ensuremath{+4.3}}
\newcommand{\wdT}{3.9}
\newcommand{\wdTHi}{\ensuremath{+10.6}}
\newcommand{\wdTLo}{\ensuremath{-4.0}}
\newcommand{\wdTotal}{24.0}

\title{Is It the Edit or the Rerun?\\Decomposing Recorded Repairs in Reflective Prompt Optimization}
\author{Zhengtao Gui$^1$ \quad Liner Xiang$^1$ \quad Jingyi Guo$^2$ \quad Weining Shen$^1$ \\[3pt] {\normalfont\large $^1$University of California, Irvine \qquad $^2$The Pennsylvania State University}}
\hypersetup{pdfauthor={Zhengtao Gui, Liner Xiang, Jingyi Guo, Weining Shen},pdftitle={Is It the Edit or the Rerun? Decomposing Recorded Repairs in Reflective Prompt Optimization}}
\begin{document}
\maketitle

\begin{abstract}
Reflective prompt optimizers use feedback on failed examples to edit a program. An edit can raise the score on a previously failed example, a \emph{trigger repair}. GEPA retains an edit only if the total score rises across the minibatch. Examples from accepted edits leave open how much of a repair comes from run-to-run variation, selection, or the feedback itself. We decompose a repair into rerun noise, acceptance selection, non-targeted improvement, and targeted repair, using four controls: rerunning the unedited program, scoring every proposed edit, testing edits written without feedback, and comparing edits that did and did not see a failure. Across four GEPA tasks, the smallest estimated share of edits' gain on shown failures reproduced by a rerun was \wdShare\%. On two tasks the rerun gain exceeded the edits' gain. On accepted IFBench proposals, the unchanged parent exceeds its recorded score in 52\% of reruns. With one task model, edits also improve failures they never saw. In the randomized experiment, the estimated gains from seeing a failure were 1.0 and 0.0 points for the two reflection models. Trigger repairs alone thus do not show learning from failures.
\end{abstract}

\section{Introduction}
\begin{figure*}[t]
\centering
\includegraphics[width=\textwidth]{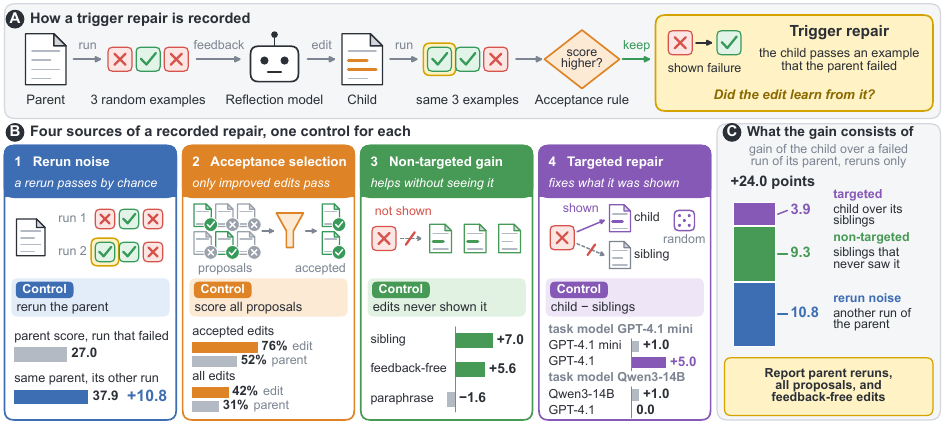}
\caption{\textbf{What a recorded trigger repair consists of.} (A) How a reflective optimizer records a trigger repair. (B) The four sources of a recorded repair, each with its control and the main finding for GEPA on IFBench; scores are on a scale of 0 to 100. Only the last source is specific to the failures that the edit saw. (C) The gain of a child over a failed re-execution of its parent, by source, on the \wdCases{} cases with an eligible sibling. Most of this gain is also obtained by another run of the parent or by sibling edits.}
\label{fig:overview}
\end{figure*}

Reflective prompt optimizers and self-improving agents operate in a loop: a \emph{task model} runs the current program, the \emph{parent}, on a few examples; its outputs and the evaluation feedback are given to a \emph{reflection model}, which rewrites an instruction of the program; and the system decides whether to retain the edited program, the \emph{child}. Reflexion, ProTeGi, and GEPA follow variants of this loop for memory and prompts \citep{shinn2023reflexion,pryzant2023protegi,agrawal2025gepa}, and the Darwin G\"odel Machine (DGM) for the code of an agent \citep{zhang2025dgm}. GEPA accepts an edit only if the child scores strictly higher than the parent on the examples shown to the edit, and AdaGEPA, STEVE, and Self-Healing Harness also require an improvement on the triggering examples \citep{chen2026adagepa,xu2026steve,selfhealing2026}. An improvement on a shown failure, which we call a \emph{trigger repair} (Figure~\ref{fig:overview}A), contributes to this total but can be offset by losses on other examples. It is also the most direct evidence that these optimizers learn from their failures \citep{agrawal2025gepa,singh2026mage}.

Existing work examines related questions. Evaluations of the final outcome report held-out scores of the accepted edits \citep{agrawal2025gepa}. Studies of noise in acceptance decisions show that scores on the examples used for selection overstate held-out scores \citep{hu2026winnerscurse}, and feedback ablations compare final scores across feedback conditions, including edits written without any example \citep{melcer2025textualgradients,zhou2026reflectorsee}. For a single recorded repair, however, explanations other than learning remain. A stochastic program can pass a failed example simply by being run again. An acceptance rule retains only the edits whose score on the shown examples rose. An edit can also raise the score on these examples regardless of which failures it saw. In published work, the description of learning from failures rests most often on examples, usually taken from accepted edits, and the unchanged parent is rarely run again (Appendix~\ref{app:literature}). It therefore remains open how much of a recorded trigger repair comes from the way it is recorded, against a single run of the parent and only for accepted edits, and how much of the rest depends on the failures shown to the edit.

To address these questions, we decompose a recorded trigger repair into four sources and give a control for each (Figure~\ref{fig:overview}). \emph{Rerun noise} is measured by running the unchanged parent again on the same examples. \emph{Acceptance selection} is measured by scoring every proposed edit, accepted or rejected, and by checking how often new runs of the child and of the unchanged parent pass the acceptance rule. \emph{Non-targeted improvement} is measured with edits that did not see the failure: \emph{sibling edits}, which were written for the same parent from other failures; \emph{feedback-free edits}, which were written without any example; and \emph{paraphrase edits}, which only reword the instruction. \emph{Targeted repair} is the remaining part, the gain specific to the failures the edit was shown; general lessons drawn from other failures count as non-targeted improvement. We compare an edit and its siblings on the same failure, using both archived and newly randomized minibatches.

We apply the controls to GEPA, whose released archive stores every proposed edit together with the examples it was shown \citep{agrawal2025gepa}. We re-execute the archived edits of an instruction-following task, IFBench \citep{pyatkin2025ifbench}, and of a mathematics task, AIME, and generate new edits from the archived examples with two reflection models. We also run a randomized experiment with a second task model and rerun two further tasks for the first two sources. For two further systems, DGM and the workflow optimizer AFlow \citep{zhang2025aflow}, the released logs allow some of the controls. We summarize our contributions as follows:
\begin{enumerate}[leftmargin=*]
\item \textbf{A decomposition of the trigger repair.} For optimizers whose acceptance criterion is a score increase on the shown examples, we propose a decomposition of a recorded trigger repair into rerun noise, acceptance selection, non-targeted improvement, and targeted repair. Acceptance selection changes which proposals enter the average. Figure~\ref{fig:overview}C separates the other three components on the same cases.
\item \textbf{Controls that isolate each source.} The four controls are rerunning the unchanged parent; scoring every proposal; comparing edits that did not see a failure with the rerun parent; and comparing an edit with its siblings on the same failure, holding the parent and evaluation example fixed. The controls need only released logs or a re-execution on the same examples.
\item \textbf{Experimental design and findings on GEPA.} We re-execute the archived proposals of GEPA on four tasks and run a randomized experiment with a second task model. A large part of a recorded repair does not depend on the edit: the unchanged parent often passes the acceptance rule on a rerun. With one task model, edits also gain on failures they never saw. In the randomized experiment, the estimated gains over sibling edits were 1.0 point for Qwen3-14B and 0.0 for GPT-4.1.
\end{enumerate}

\section{Related Work}
\label{sec:related}
\paragraph{Reflection and feedback.}
Reflective optimizers update prompts, memory, or code from feedback on earlier runs \citep{shinn2023reflexion,agrawal2025gepa,zhang2025dgm,liu2026autoresearchclaw}, whereas self-correction and self-debugging revise an answer within one episode \citep{madaan2023selfrefine,huang2024cannot,kamoi2024when,chen2024selfdebug,pan2025lemma}. Studies of what feedback contributes find that it outperforms feedback-free rewriting on two of three datasets \citep{melcer2025textualgradients} and that a strategy without examples has the best mean rank in improving its parents \citep{zhou2026reflectorsee}. Studies of its quality find that optimizers often fail to identify the causes of errors \citep{ma2024optimizers}, that GEPA can degrade a flawed initial prompt \citep{liu2026reflectiondark}, and that successful cases or regression checks limit losses on previously correct inputs \citep{wu2024strago,koh2026contrastive,xu2026steve}. Further analyses concern families of edits \citep{gong2026editlevel}, failure avoidance \citep{huang2026benchtrace}, repair versus repeated sampling \citep{luan2026repairresample,olausson2024selfrepair}, and the separation of policy generation from execution \citep{gepaunreliable2026}. These studies compare final or held-out scores across conditions; we examine a single recorded repair, with the rerun parent and sibling edits as controls.

\paragraph{Acceptance and selection noise.}
An acceptance rule selects among noisy scores. Gains measured on a reused selection set overstate held-out gains \citep{hu2026winnerscurse}, and the same inflation arises when tuned configurations are reported on reused benchmark items \citep{xu2026siren}. At the level of whole runs, identical runs of memory-based self-improving agents differ by up to 10 percentage points \citep{ye2026fragility}, and about half of the runs of six prompt optimizers score below the zero-shot prompt \citep{zhang2026coinflip}. Proposed solutions include statistical acceptance tests, evaluation-sample selection, proxy-reward calibration, and stopping rules \citep{shawn2026pace,wang2026apex,noh2026cise,yin2026enough}. Closest to our controls, Self-Healing Harness finds that many rejected proposals also improve their trigger \citep{selfhealing2026}, AdaGEPA distinguishes local repair, parent-level improvement, and frontier progress \citep{chen2026adagepa}, and one analysis in EvoPathBench evaluates every candidate on held-out episodes \citep{lin2026evopathbench}. We add a rerun of the unchanged parent on the shown examples, which measures how much of a recorded repair requires no edit.

\section{Four Sources of a Trigger Repair}
\label{sec:method}
A reflective optimizer records a trigger repair when a child scores higher than its parent on the failures that the edit was shown (Figure~\ref{fig:overview}A). Such a record has four possible sources, each with a control (Figure~\ref{fig:overview}B). Rerun noise and acceptance selection arise from how repairs are recorded, against a single run and only for retained edits; non-targeted improvement and targeted repair are what the edit adds, the former regardless of the shown failures and the latter because of them.

\subsection{Setup and recorded repair}
Let $p$ be a parent program. The reflection model writes an edit of $p$, called a \emph{proposal}, from a minibatch $M$ of training examples, each with the parent's output and its evaluation feedback. Applying the edit gives a child $c$, which the optimizer accepts or rejects. The examples in $M$ are \emph{shown} to the edit, and all others are \emph{unshown}. The \emph{shown failures} $\Sh\subseteq M$ are the shown examples on which the parent scores below the maximum. The score of the parent in the run that produced the feedback is its \emph{recorded score}, and the \emph{recorded gain} of a child on an example is its recorded score minus that of the parent. The child repairs a failure $i$ of the parent, written $R_c(i)=1$, if its score on $i$ is strictly higher than the recorded score of the parent; otherwise $R_c(i)=0$. A \emph{trigger repair} is the repair of a shown failure.

To compare shown failures with other failures of the same parent, let the \emph{comparison set} $C$ be a set of failures of the parent that were not shown to the edit, and let the \emph{repair rate} on a set be the share of its examples that the child repairs. The \emph{repair gap}
\begin{equation}
 D_c(C)=\frac{1}{|\Sh|}\sum_{i\in\Sh}R_c(i)
 -\frac{1}{|C|}\sum_{i\in C}R_c(i)
 \label{eq:observed_contrast}
\end{equation}
is the repair rate on the shown failures minus that on $C$. We report repair rates for the released logs and differences in mean score for the re-execution, in which all programs are scored on the same examples.

\subsection{Rerun noise and acceptance selection}
\label{sec:recorded}
\begin{table}[t]
\centering\small
\setlength{\tabcolsep}{2.1pt}
\begin{tabular}{@{}lrcccc@{}}
\toprule
Records & Prop. & {\scriptsize Rerun} & {\scriptsize Accept.} & {\scriptsize Non-targ.} & {\scriptsize Targeted}\\
\midrule
GEPA logs, six tasks & \revTwoGepaEligible & -- & $\circ$ & -- & --\\
IFBench & \reProposals & \checkmark & \checkmark & \checkmark & \checkmark\\
AIME & \amProposals & \checkmark & $\circ$ & $\circ$ & \checkmark\\
IFBench (Qwen3-14B) & \sqEdits & \checkmark & \checkmark & $\circ$ & \checkmark\\
LiveBench-Math & 65 & \checkmark & \checkmark & -- & --\\
PUPA & 160 & \checkmark & \checkmark & -- & --\\
\bottomrule
\end{tabular}
\caption{Records used for each source, with the number of proposals: the control was run ($\checkmark$), run in part ($\circ$), or not run (--). The logs give a bound over all proposals; AIME and the Qwen3-14B experiment have sibling edits only. The task model is GPT-4.1 mini unless otherwise noted.}
\label{tab:scope}
\end{table}

\paragraph{Rerun noise.}
A stochastic program can pass a previously failed example simply by being run again \citep{miller2024errorbars}. Conditioning on a failure in one run can produce regression to the mean on the next. For example, if independent runs have a pass probability of 0.4, the unchanged parent still has a 40\% chance of passing after a failure. If the child is compared with the recorded score of the parent, examples that the parent itself would pass on another run are therefore counted as repaired by the edit. The control is to run the unchanged parent again on the same examples. The amount by which this \emph{rerun parent} exceeds the recorded score is the rerun noise, and the gain of the child is measured against the rerun parent instead.

\paragraph{Acceptance selection.}
\label{sec:selection}
An acceptance rule can create a large repair gap even when showing a failure has no effect. Suppose that every edit repairs exactly one of the $N>1$ failures of the parent, chosen independently of the one failure that it is shown, and that an edit is accepted only if it repairs the shown failure. Every accepted edit then repairs its shown failure and no other, so the repair gap among accepted edits is 100 percentage points, although no edit learns from the failure that it is shown. The control is to include the rejected proposals and to compute the repair gap over all proposals, which removes the selection made by the rule. In the logs, rejected proposals were not scored on the comparison set. The gap over all proposals then cannot be computed exactly, but it can be bounded by setting the missing repair rates to their smallest and largest possible values \citep{manski1990bounds} (Appendix~\ref{app:proposal-bounds}). Since the rule compares single runs, we also apply it to new runs of the child, which tests whether the decision holds, and of the unchanged parent, which shows how often a program without any edit would pass.

\subsection{Non-targeted improvement}
\label{sec:nontargeted}
An edit can raise the score on the shown failures regardless of which failures it saw. The control is to compare three kinds of edits that did not see a given failure with the rerun parent. \emph{Sibling edits} are proposals for the same parent written from other minibatches; their gain may come from lessons drawn from other failures. A \emph{feedback-free edit} is written from the same reflection prompt without any example, which separates such lessons from rewriting that needs no feedback. A \emph{paraphrase edit} rewords the instruction of the parent without adding content. It shows the effect of a change of wording alone \citep{sclar2024quantifying,mizrahi2024state,gui2026robustness}, which may help because the shown failures are examples that the current wording handles poorly.

\subsection{Targeted repair}
\label{sec:targeted}
Targeted repair is the part of the gain that an edit obtains because the failure was among the examples it was shown. In the special case where $m$ of the $N$ failures of a parent are shown uniformly at random, the expected difference between the repair rates on shown and unshown failures equals the average effect of including a failure among the $m$ shown \citep{hudgens2008interference} (Appendix~\ref{app:inference}). The shown and unshown failures of one edit are different examples, however, so this difference also reflects their difficulty. The control is therefore to compare programs on the same failure. For a failure that was shown to one child, the \emph{siblings} of this child are the other children of the same parent that were written from other minibatches and did not see this failure. We compare the score of the child on the failure with the mean score of its siblings. This holds the parent and the failure fixed while the other feedback examples can vary.

The comparison requires at least two proposals per parent. In the randomized experiment of Section~\ref{sec:randomized}, the parents are fixed and we draw the minibatches ourselves, so the contrast averages over randomly drawn batches containing or omitting the failure. In the archived runs, GEPA also chooses which parents are edited again, so there we read it as a comparison on the same failure. The effect that it measures may come from the feedback on the failure or only from the presence of the example in the prompt of the reflection model; we use shown examples that the parent passed to check for an advantage even in the absence of a failure.

\section{Experimental Setup}
\label{sec:data}
\begin{figure*}[t]
\centering
\includegraphics[width=\textwidth]{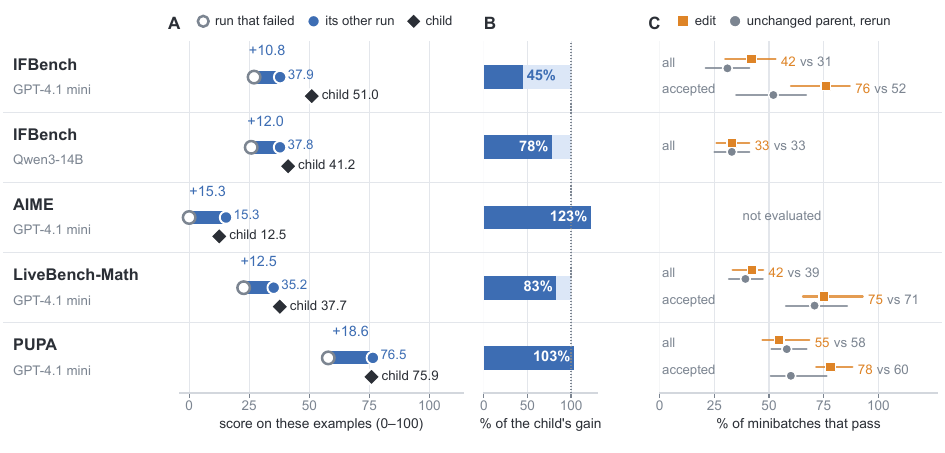}
\caption{\textbf{The first two sources for every task and task model.} (A) Mean score, on a scale of 0 to 100, on examples that the unchanged parent fails in one re-execution: this run, its other run, and the children that were shown the example. (B) Share of the gain of these children over the failed run that the other run reproduces. The dotted line marks 100\%. For Qwen3-14B we use edits by Qwen3-14B. (C) Share of minibatches on which the edit and the rerun parent exceed the recorded total score of the parent, over all edits and over accepted edits, with 95\% confidence intervals. Tables~\ref{tab:summary} and~\ref{tab:rule} report the estimates.}
\label{fig:tasks}
\end{figure*}

\subsection{Systems, data, and scoring}
We study GEPA \citep{agrawal2025gepa}. In every iteration, GEPA draws three training examples at random, independently of the parent, and skips the iteration if the parent passes all three. It accepts a proposal only if the total score of the child on the three examples is strictly higher than that of the parent. An accepted child is then scored on a separate validation set, which is used to choose later parents and is never shown to the reflection model. The authors of GEPA released an archive with the logs of \gepaRuns{} optimization runs on six tasks (HotpotQA, IFBench, HoVer, PUPA, AIME-2025, and LiveBench-Math), with GPT-4.1 mini or Qwen3-8B as the task model. For every proposal, accepted or rejected, the archive records the parent, the shown examples, and the scores of parent and child on the minibatch; for accepted children, also the validation scores. A \emph{training failure} or \emph{validation failure} of a parent is a training or validation example on which this parent's archived score is below the maximum. Table~\ref{tab:scope} lists the records used.

The main re-execution covers IFBench and AIME, with GPT-4.1 mini as the task model and the reflection model. In IFBench \citep{pyatkin2025ifbench}, a response must satisfy the explicit constraints stated in the query; GEPA uses a program of two modules, each a call to the task model with its own instruction, and scores a response by the fraction of constraints that it satisfies. We chose IFBench because its grader is rule-based and its program needs neither retrieval nor a model-based judge. AIME is a task on which targeted repair should be easy to obtain: its program has one module and is scored by exact match, and the feedback contains the full worked solution to every shown problem. Scores are the task metric multiplied by 100; score differences are given in points and rate differences in percentage points (pp).

\subsection{Comparisons and re-execution}
\begin{table*}[t]
\centering\footnotesize
\setlength{\tabcolsep}{3.2pt}
\renewcommand{\arraystretch}{1.0}
\begin{tabular}{@{}lr@{\hspace{2.5pt}}lr@{\hspace{2.5pt}}lr@{\hspace{2.5pt}}lr@{\hspace{2.5pt}}lr@{\hspace{2.5pt}}l@{}}
\toprule
 & \multicolumn{2}{c}{\textbf{IFBench}} & \multicolumn{2}{c}{\textbf{IFBench}} & \multicolumn{2}{c}{\textbf{AIME}} & \multicolumn{2}{c}{\textbf{LiveBench-Math}} & \multicolumn{2}{c}{\textbf{PUPA}}\\[-1pt]
 & \multicolumn{2}{c}{{\scriptsize\color{black!75}GPT-4.1 mini}} & \multicolumn{2}{c}{{\scriptsize\color{black!75}Qwen3-14B}} & \multicolumn{2}{c}{{\scriptsize\color{black!75}GPT-4.1 mini}} & \multicolumn{2}{c}{{\scriptsize\color{black!75}GPT-4.1 mini}} & \multicolumn{2}{c}{{\scriptsize\color{black!75}GPT-4.1 mini}}\\
\midrule
\multicolumn{11}{@{}l@{}}{\rule{0pt}{2.2ex}\textbf{Rerun noise}\hspace{0.6em}{\scriptsize\color{black!62}on examples that the unchanged parent fails in one run}}\\
\quad Other run $-$ failed run & $\mathbf{+10.8}$ & {\scriptsize\color{black!75}[$6.5$, $15.2$]} & $\mathbf{+12.0}$ & {\scriptsize\color{black!75}[$8.1$, $16.3$]} & $\mathbf{+15.3}$ & {\scriptsize\color{black!75}[$10.3$, $21.6$]} & $\mathbf{+12.5}$ & {\scriptsize\color{black!75}[$7.8$, $19.0$]} & $\mathbf{+18.6}$ & {\scriptsize\color{black!75}[$13.6$, $24.8$]}\\
\quad Share of child's gain (\%) & \multicolumn{2}{c}{45} & \multicolumn{2}{c}{78} & \multicolumn{2}{c}{$123$} & \multicolumn{2}{c}{83} & \multicolumn{2}{c}{$103$}\\
\noalign{\vskip0.9pt{\color{black!28}\hrule height0.3pt}\vskip0.2pt}
\multicolumn{11}{@{}l@{}}{\rule{0pt}{2.2ex}\textbf{Acceptance selection}\hspace{0.6em}{\scriptsize\color{black!62}minibatches that pass the rule against the recorded parent score (\%)}}\\
\quad Re-executed edit & $42$ & {\scriptsize\color{black!75}[$30$, $53$]} & $33$ & {\scriptsize\color{black!75}[$26$, $41$]} & \multicolumn{2}{c}{\color{black!35}--} & $42$ & {\scriptsize\color{black!75}[$33$, $47$]} & $55$ & {\scriptsize\color{black!75}[$47$, $68$]}\\
\quad Rerun parent & $31$ & {\scriptsize\color{black!75}[$21$, $41$]} & $33$ & {\scriptsize\color{black!75}[$25$, $41$]} & \multicolumn{2}{c}{\color{black!35}--} & $39$ & {\scriptsize\color{black!75}[$32$, $47$]} & $58$ & {\scriptsize\color{black!75}[$51$, $67$]}\\
\noalign{\vskip0.9pt{\color{black!28}\hrule height0.3pt}\vskip0.2pt}
\multicolumn{11}{@{}l@{}}{\rule{0pt}{2.2ex}\textbf{Non-targeted improvement}\hspace{0.6em}{\scriptsize\color{black!62}gain over the rerun parent on failures that the edit did not see}}\\
\quad Sibling edits & $\mathbf{+7.0}$ & {\scriptsize\color{black!75}[$2.4$, $11.8$]} & $+1.1$ & {\scriptsize\color{black!75}[${-}2.4$, $4.4$]} & $+1.0$ & {\scriptsize\color{black!75}[${-}1.6$, $3.0$]} & \multicolumn{2}{c}{\color{black!35}--} & \multicolumn{2}{c}{\color{black!35}--}\\
\quad Feedback-free edits & $\mathbf{+5.6}$ & {\scriptsize\color{black!75}[$1.3$, $9.9$]} & \multicolumn{2}{c}{\color{black!35}--} & \multicolumn{2}{c}{\color{black!35}--} & \multicolumn{2}{c}{\color{black!35}--} & \multicolumn{2}{c}{\color{black!35}--}\\
\noalign{\vskip0.9pt{\color{black!28}\hrule height0.3pt}\vskip0.2pt}
\multicolumn{11}{@{}l@{}}{\rule{0pt}{2.2ex}\textbf{Targeted repair}\hspace{0.6em}{\scriptsize\color{black!62}child $-$ siblings on shown failures}}\\
\quad Reflection: task model & $+1.0$ & {\scriptsize\color{black!75}[${-}1.2$, $3.7$]} & $+1.0$ & {\scriptsize\color{black!75}[${-}1.3$, $3.4$]} & $+1.5$ & {\scriptsize\color{black!75}[${-}6.9$, $9.9$]} & \multicolumn{2}{c}{\color{black!35}--} & \multicolumn{2}{c}{\color{black!35}--}\\
\quad Reflection: GPT-4.1 & $\mathbf{+5.0}$ & {\scriptsize\color{black!75}[$1.6$, $9.2$]} & $0.0$ & {\scriptsize\color{black!75}[${-}2.6$, $2.6$]} & \multicolumn{2}{c}{\color{black!35}--} & \multicolumn{2}{c}{\color{black!35}--} & \multicolumn{2}{c}{\color{black!35}--}\\
\bottomrule
\end{tabular}
\caption{Estimates of the four sources of a recorded repair for GEPA, by task and task model, with 95\% confidence intervals from resampling parents; scores are on a scale of 0 to 100, and differences in bold have intervals that exclude zero. Rerun noise uses re-executed scores only, and the acceptance rows are computed over all edits. In the Qwen3-14B column, rows above targeted repair use Qwen3-14B edits. Sibling edits are archived edits (for Qwen3-14B, new edits); targeted repair uses six new edits per minibatch, with the task model itself or GPT-4.1 as the reflection model (for AIME, the archived edits).}
\label{tab:summary}
\end{table*}

For rerun noise, we execute each IFBench parent and all of its children twice, at temperature 1 as in the archived runs, on every training example shown to any of the children and on five archived validation failures of the parent. On AIME, we execute the parent twice on every training problem that it failed in the archive, together with every child shown the problem and up to four sampled siblings. For acceptance selection, we apply the acceptance rule of GEPA to the re-executed scores of every child and, for reference, to those of the unchanged parent. Each is compared with the recorded score of the parent and with another run of the parent. For the recorded score, we sum the three full-precision scores in the proposal log. Ties fail the strict comparison. The first comparison follows the decision of GEPA, and the second removes the noise of the recorded score. In the logs of all runs, we also compute the repair gap by acceptance status, with the validation failures of the parent as the comparison set.

For non-targeted improvement, we regenerate, for every IFBench proposal, the edit with the original prompt and its archived examples to obtain a \emph{regenerated feedback edit}, and pair it with a feedback-free edit, in which the examples are replaced by a one-sentence description of the task; both are executed on the training and validation failures of the parent. For every parent, we also generate six paraphrase edits, which are executed on its training failures. For targeted repair, a single archived edit per minibatch gives an unstable estimate, so we generate six new edits from every archived minibatch with each of two reflection models, GPT-4.1 mini and the stronger GPT-4.1; averaging over six edits reduces the variation between single edits. We also compare child and siblings on shown examples that the parent passed (Section~\ref{sec:targeted}). All comparisons report means over pairs of an example with a proposal or a parent, with 95\% confidence intervals from a percentile bootstrap that resamples parents. The samples and the comparisons listed in Appendix~\ref{app:reexec} were fixed before the executions were run; the others, including the rerun and acceptance-rule comparisons on IFBench, were made afterwards.

\subsection{Other models, tasks, and systems}
\label{sec:randomized}
The proposals above come from archived runs with one task model, in which GEPA drew the minibatches. We therefore run a randomized experiment of our own with a second task model, Qwen3-14B. The parents are \sqParents{} programs from the archived IFBench runs with Qwen3-8B. For every parent, we draw three minibatches of three training examples at random, skipping those that the parent passes completely, as GEPA does. Qwen3-14B and GPT-4.1 each write six edits per minibatch; every edit is executed once, and the parent twice more, on the nine examples in the parent's minibatches.

To see whether the first two sources recur on other tasks, we also re-execute, with GPT-4.1 mini, the archived proposals of the two remaining tasks in the archive that need no retrieval server: PUPA \citep{li2025papillon}, in which a query is delegated to an external model without revealing personal information, and LiveBench-Math \citep{white2025livebench}, a set of mathematics questions. Every parent is run twice on the examples shown to its children, and every child twice on its own minibatch. Both analyses were fixed in advance (Appendix~\ref{app:reexec}). Two further systems allow some of the controls: AFlow \citep{zhang2025aflow} evaluates every workflow several times, which allows the rerun control (Appendix~\ref{app:aflow}), and DGM chooses at random the failed task from which an edit is proposed, which allows the comparison of shown and unshown failures (Appendix~\ref{app:dgm}).

\section{Results}
\label{sec:results}
\begin{figure*}[t]
\centering
\includegraphics[width=\textwidth]{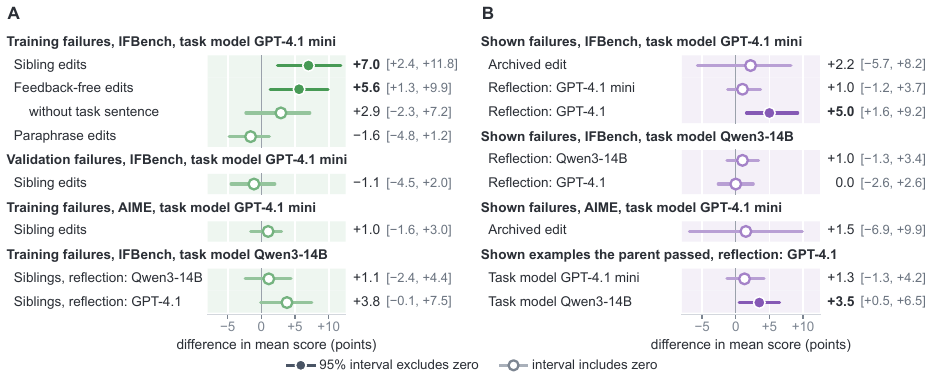}
\caption{\textbf{What the edit adds.} (A) Non-targeted improvement: gain over the rerun parent of edits that did not see the failure. (B) Targeted repair: child minus its siblings on the example in the child's minibatch. Differences in mean score are in points, with 95\% confidence intervals from resampling parents, not adjusted for multiple comparisons. Table~\ref{tab:pool} gives the values of panel A by set of examples.}
\label{fig:edit}
\end{figure*}

\subsection{A rerun reproduces much of the gain}
\label{sec:rerun}
Running the unchanged parent again reproduces a large part of the gain of an edit (Figure~\ref{fig:tasks}A). For IFBench with GPT-4.1 mini, we use the \wdCases{} cases in which a parent fails a shown example in one of two runs and at least one sibling edit has not seen that example (Figure~\ref{fig:overview}C). On these examples, the parent scores \wdFailed{} in the run that failed and \wdOther{} in its other run, a rise of \wdRerun{} points without any edit; the children that were shown these examples score \wdChild. The children thus exceed the failed run by \wdTotal{} points, of which the rerun alone accounts for \wdShare\% (95\% CI [\shIfmLo, \shIfmHi], wide because ratios of estimates are heavy-tailed; \citealp{hinkley1969ratio,marsaglia2006ratios,yang2023normalratio}). The rise is larger when the archived score is the reference, as in the record of GEPA: on the failures shown to their children in the archive, the parents score \reArchParent{} in the archive and \reFreshParent{} when re-executed, a rise of \reRerun{} points, whereas the gain recorded for the children is 23.0 points (Table~\ref{tab:reexec}). Two properties of the archive add to this rise: it contains only minibatches with at least one failure, and its runs reused cached model outputs (Appendix~\ref{app:reexec}).

\subsection{The acceptance rule responds to noise}
\label{sec:gate}
The acceptance rule compares a single run of the child with a single run of the parent, so a program without any edit often passes it (Figure~\ref{fig:tasks}C). On the minibatches of accepted proposals, a re-executed child exceeds the recorded score of the parent in \rvGateAcc\% of the cases, and a new run of the unchanged parent does so in \rnParentAcc\%, a difference of \rnGateDiff{} pp (95\% CI [\rnGateDiffLo, \rnGateDiffHi]). Over all \reProposals{} proposals, of which \grAccN{} were accepted, the two shares are \rnAllChild\% and \rnAllParent\%. When both are run again, about a third of the archived decisions change (Appendix~\ref{app:reexec}). The rule thus favors cases in which the recorded score of the parent happened to be low: for accepted proposals, the archive records a rise from \reAccArchParent{} to \reAccArchChild{} on shown failures, whereas the re-executed parents score 43.5 and the re-executed children \reAccFreshOwner{} (Table~\ref{tab:reexec}). The rule remains informative: accepted children score about 22 points above the rerun parent ([\rxAccGainLo, \rxAccGainHi]), and rejected children show no gain over it.

The same selection appears in the logs of all \gepaRuns{} runs. With the validation failures of the parent as the comparison set, the repair gap is $\revTwoGepaSelectedD$ pp among accepted proposals and at most \revTwoGepaAllUpper{} pp over all proposals; the latter is an upper bound because rejected proposals have no validation scores (Appendix~\ref{app:gepa_extra}).

\subsection{Edits gain on failures they never saw}
\label{sec:reexec}
With GPT-4.1 mini as the task model, edits gain on training failures that they did not see (Figure~\ref{fig:edit}A). On a failure shown to one child, the siblings of this child score \reGeneric{} points above the rerun parent, although they did not see it. Edits written without any example obtain a similar gain: feedback-free edits score 5.6 points above the rerun parent on the same failures. Paraphrase edits differ from the rerun parent by \paDiff{} points (95\% CI [$-4.8$, $1.2$]). Two limitations apply. The feedback-free prompt contains a one-sentence description of the task, and without it the gain is 2.9 points, with an interval that includes zero (Appendix~\ref{app:reexec}). When examples are resampled together with parents, the intervals of the sibling and feedback-free gains also include zero ([\twSibLo, \twSibHi] and [\twFfLo, \twFfHi]), whereas that of the rise between the two runs of the parent does not ([\twRiseLo, \twRiseHi]).

We find no clear gain on validation failures. On the archived validation failures of the parent, which were shown to no edit, siblings, regenerated feedback edits, and feedback-free edits differ from the rerun parent by \vfFf{} to \vfFb{} points. We could not identify the reason: neither the constraint types of the two sets nor the selection of parents by their validation scores explains the contrast (Appendix~\ref{app:reexec}).

\subsection{Targeted repair is small}
\label{sec:aime}
We measure targeted repair with six new edits per minibatch in four combinations of task model and reflection model (Table~\ref{tab:summary}, Figure~\ref{fig:edit}B). The randomized experiment gives the cleanest estimate, because its parents are fixed and we draw the minibatches: with Qwen3-14B as the task model, the estimated child-minus-sibling differences are \sqQT{} and \sqGT{} points for edits by Qwen3-14B and GPT-4.1, although an effect of 3.4 to 3.7 points would be detected with 80\% power. The archived minibatches, with GPT-4.1 mini as the task model, give a comparison on the same failure. With GPT-4.1 mini as the reflection model, the child scores 1.0 point above its siblings, and the archived edits, one per minibatch, give 2.2 points ([\reTLo, \reTHi]). With GPT-4.1 as the reflection model, the difference is \srT{} points, the largest that we observe, but its interval includes zero when examples are resampled together with parents ([\rvBothLo, \rvBothHi]; Appendix~\ref{app:reexec}). On shown examples that the parent passed, where there is no failure to repair, the child still scores \ppT{} points above its siblings with GPT-4.1 edits ([\ppTLo, \ppTHi]) and \sqGPass{} points with Qwen3-14B as the task model ([\sqGPassLo, \sqGPassHi]), so seeing an example may itself explain part of the \srT{} points. On AIME, where an edit that saw a failed problem also saw its worked solution, the child scores only 1.5 points above its siblings, although only effects of about twelve points would be detected.

The cases of Section~\ref{sec:rerun} show the three parts together (Figure~\ref{fig:overview}C): of the \wdTotal{} points by which the children exceed a failed run of the parent, \wdRerun{} are reproduced by the other run of the parent, \wdSib{} are also obtained by siblings, and \wdT{} remain for the child over its siblings, with an interval that includes zero.

\subsection{Noise and selection recur across tasks}
\label{sec:second}
The first two sources recur wherever we measured them (Figure~\ref{fig:tasks}, Table~\ref{tab:summary}). For rerun noise, the mean parent score rises on the other run in each setting: by \sqBetween{} points with Qwen3-14B as the task model, by \lbRise{} points on LiveBench-Math, and by \puRise{} points on PUPA, which is \lbShare\% and all of the gain of the children on the latter two tasks; on PUPA, the other run of the parent scores slightly above the children. On AIME, the other run of the parent solves \amFoOther\% of the problems that it failed, more than the children that were shown these problems. For acceptance selection, the estimated pass rates for the unchanged parent and the edits over all proposals are \lbAllParent\% against \lbAllChild\% on LiveBench-Math and \puAllParent\% against \puAllChild\% on PUPA, and \sqRuleParent\% against \sqQRuleChild\% and \sqGRuleChild\% for the edits written by Qwen3-14B and by GPT-4.1 in the Qwen3-14B experiment.

Non-targeted improvement is weaker with Qwen3-14B as the task model (Figure~\ref{fig:edit}A): siblings score \sqQSibGain{} and \sqGSibGain{} points above the rerun parent for edits by Qwen3-14B and by GPT-4.1, with intervals that include zero.

\section{Conclusion}
In GEPA, rerunning the unchanged parent reproduces at least \wdShare\% of the estimated gain on shown failures across the four tasks. The unchanged parent often passes the acceptance rule on a new run. With GPT-4.1 mini on IFBench, sibling edits gained 7.0 points over the rerun parent on training failures, while paraphrases averaged 1.6 points below it. In the randomized Qwen3-14B experiment, both reflection models gave small estimated gains over siblings, with intervals spanning zero.

To assess what an optimizer learns from failures, we recommend recording all proposals. An evaluator can rerun the unchanged parent on the same examples, add a feedback-free edit and a paraphrase, and, to measure targeted repair, draw the shown examples at random and compare each edit with its siblings.

\section*{Limitations}
Our re-execution experiments use GEPA and automatically scored English tasks. Rerun noise is measured on four tasks and acceptance selection on three, whereas the other two sources are measured mainly on IFBench. The sibling comparison requires several proposals per parent. Its experimental interpretation depends on randomized minibatches. The models are accessed through an API and may change over time, so archived and re-executed scores are not exactly comparable. Finally, we study the acceptance signal and do not measure the test performance of any system.

\section*{Ethical Considerations}
We use public materials under their original licenses: MIT for the GEPA code and Apache-2.0 for the DGM code. We did not find separate licenses for the DGM run logs or the AFlow results, so we do not redistribute them. We report derived statistics and cite the source datasets. The analysis code will be released publicly soon. The re-execution uses automatically scored public benchmark examples and involves no human participants.

\bibliography{references}
\appendix
\section{Definitions and Derivations}
\label{app:inference}
\subsection{Effect of having a failure among the shown examples}
This subsection shows what the difference between shown and unshown failures estimates when the shown failures are drawn at random (Section~\ref{sec:targeted}). Consider a fixed parent with $N$ failures, and let $\Sh$ be a subset of $m$ failures chosen uniformly at random, with $1\leq m<N$. An edit is generated from $\Sh$, and $Y_i(\Sh)$ denotes its repair outcome on failure $i$, which is 1 if the child repairs $i$ and 0 otherwise. Define $\mu_i^{\rm in}=\mathbb{E}[Y_i(\Sh)\mid i\in\Sh]$ and $\mu_i^{\rm out}=\mathbb{E}[Y_i(\Sh)\mid i\notin\Sh]$, where the expectations are also taken over the randomness of generation and evaluation. Since each failure is included with probability $m/N$,
\begin{align*}
 \mathbb{E}\!\left[\frac1m\sum_{i\in\Sh}Y_i(\Sh)\right]
 &=\frac1N\sum_i\mu_i^{\rm in},\\
 \mathbb{E}\!\left[\frac1{N-m}\sum_{i\notin\Sh}Y_i(\Sh)\right]
 &=\frac1N\sum_i\mu_i^{\rm out}.
\end{align*}
When every edit is scored on all $N$ failures, the expected difference between the repair rates on shown and unshown failures therefore equals
\begin{equation}
 T_m=\frac{1}{N}\sum_i\left(\mu_i^{\rm in}-\mu_i^{\rm out}\right),
 \label{eq:policy_target}
\end{equation}
that is, the average change in the probability that a failure is repaired when it is among the shown failures. Since the outcome on a failure may depend on the whole shown set, $T_m$ compares showing and not showing a failure at a fixed number $m$ of shown failures; it is not the effect of adding one failure while the rest of the feedback is held fixed.

GEPA samples examples from the full training set and skips minibatches with no failures. Our randomized experiment compares edits from the batch containing a given failure with edits from the other eligible batches for the same parent. This contrast averages over the other examples and the alternating module assignments. The number of failures varies across batches, unlike the fixed $m$ in Equation~\ref{eq:policy_target}. In the archive, earlier edits also affect whether a parent is edited again, so we interpret the sibling comparison there descriptively.

\subsection{Bounds when comparison scores are missing}
\label{app:proposal-bounds}
This subsection gives the bounds that Sections~\ref{sec:recorded} and~\ref{sec:gate} use for the repair gap over all proposals when rejected proposals have no scores on the comparison set. They follow \citet{manski1990bounds} for outcomes missing through selection. A related problem arises in self-consistency evaluation, where correctness logs alone can bound voting accuracy but generally cannot identify it without answer agreement information \citep{gui2026which}. Proposal $j$ has repair rate $r_j$ on its shown failures and repair rate $z_j\in[0,1]$ on the validation failures of its parent. Let $\mathcal{O}$ be the set of proposals with observed $z_j$ and $\mathcal{M}$ the set with missing $z_j$, and let $J=|\mathcal{O}|+|\mathcal{M}|$. The repair gap averaged over all proposals,
\[
 D_{\rm all}=\frac1J\sum_j(r_j-z_j)
\]
satisfies $L\leq D_{\rm all}\leq U$ with
\[
 \begin{aligned}
 L&=\frac1J\left[\sum_{j\in\mathcal{O}}(r_j-z_j)+\sum_{j\in\mathcal{M}}(r_j-1)\right],\\
 U&=\frac1J\left[\sum_{j\in\mathcal{O}}(r_j-z_j)+\sum_{j\in\mathcal{M}}r_j\right].
 \end{aligned}
\]
The lower bound sets every missing $z_j$ to one, and the upper bound sets it to zero. Both cases are possible: on each validation failure of the parent, the missing child score may equal the parent's score, which gives no repair, or reach the maximum score, which gives a repair. The acceptance rule uses only the shown examples, so neither case contradicts the recorded decisions. Both bounds can therefore be reached, and $U-L=|\mathcal{M}|/J$.

When the missing scores are exactly those of the rejected proposals, let $\alpha$ be the share of accepted proposals, $D_{\rm acc}$ the mean gap of the accepted proposals, and $\bar r_{\rm rej}$ the mean repair rate of the rejected proposals on their shown failures. Then $U=\alpha D_{\rm acc}+(1-\alpha)\bar r_{\rm rej}$, and for $0<\alpha<1$, $D_{\rm acc}>U$ holds exactly when $D_{\rm acc}>\bar r_{\rm rej}$. In the logs, rejected proposals repair few of their shown failures, so $\bar r_{\rm rej}$ is small, which is why the gap among accepted proposals exceeds the upper bound over all proposals in Section~\ref{sec:gate}.

\section{GEPA Log Analysis}
\label{app:gepa_extra}
\subsection{Coverage}
The six tasks of the archive are HotpotQA \citep{yang2018hotpotqa}, IFBench \citep{pyatkin2025ifbench}, HoVer \citep{jiang2020hover}, PUPA \citep{li2025papillon}, AIME-2025, and LiveBench-Math \citep{white2025livebench}, in the setup of \citet{agrawal2025gepa}. The archive (\url{https://github.com/gepa-ai/gepa-artifact}) contains 1,809 proposals that were written by the reflection model and have recorded scores; merge steps, in which GEPA combines two programs without reflection, are not counted. We use the 1,702 proposals (401 accepted and 1,301 rejected) whose shown examples can be matched to the recorded scores and whose parents have per-example validation scores. GEPA scores a child on the validation set only after accepting it, so rejected proposals have no validation scores.

GEPA first chooses the parent and then takes the next three examples from a random permutation of the training set. Reflection is skipped when the parent passes all three examples, so every proposal has at least one shown failure. A program is run on training examples only when it serves as a parent. Scores on unshown training examples therefore exist only for children that later become parents, and the logs alone cannot be used to compare shown and unshown failures within the same set of examples.

\subsection{Repair gap by acceptance status}
\label{app:log-gap}
\begin{table}[t]
\centering\small
\setlength{\tabcolsep}{4pt}
\begin{tabular}{@{}lrrl@{}}
\toprule
Proposals & $n$ & \shortstack{Repair rate, shown\\failures (\%)} & \shortstack{Repair gap\\(pp)}\\
\midrule
Accepted & \revTwoGepaBoundAccepted & \revTwoGepaEligibleAcceptedShown & $+\revTwoGepaSelectedD$\\
Rejected & \revTwoGepaBoundRejected & \revTwoGepaEligibleRejectedShown & $[\revTwoGepaRejectedLower,+\revTwoGepaRejectedUpper]$\\
All & \revTwoGepaEligible & \revTwoGepaEligibleAllShown & $[\revTwoGepaAllLower,+\revTwoGepaAllUpper]$\\
\bottomrule
\end{tabular}
\caption{Repair in the GEPA logs by acceptance status. The repair gap is the repair rate on shown failures minus the repair rate on the parent's validation failures, averaged over proposals. Rejected proposals have no validation scores, so their gap and the gap over all proposals are given as bounds (Appendix~\ref{app:proposal-bounds}).}
\label{tab:proposal-observation-bounds}
\end{table}
Table~\ref{tab:proposal-observation-bounds} gives the repair rate on shown failures and the repair gap by acceptance status. With an accepted share of $\alpha=0.236$, the upper bound over all proposals equals $\alpha$ times the gap among accepted proposals plus $(1-\alpha)$ times the repair rate of rejected proposals on their shown failures (Appendix~\ref{app:proposal-bounds}), which gives 14.0 pp. Rejected proposals repair only \revTwoGepaEligibleRejectedShown\% of their shown failures, so the second term is small and the gap among accepted proposals exceeds this bound.

\begin{table}[t]
\centering\small
\setlength{\tabcolsep}{3pt}
\begin{tabular}{@{}lrrr@{}}
\toprule
Task & Proposals & \shortstack{Gap, accepted\\(pp)} & \shortstack{Upper bound,\\all (pp)}\\
\midrule
AIME-2025 & 100 & $+51.2$ & $+18.8$\\
HotpotQA & 588 & $+61.2$ & $+12.9$\\
IFBench & 137 & $+55.6$ & $+20.5$\\
LiveBench-Math & 43 & $+40.8$ & $+17.5$\\
PUPA & 271 & $+43.0$ & $+17.4$\\
HoVer & 563 & $+46.5$ & $+10.9$\\
\bottomrule
\end{tabular}
\caption{Repair gap by task in the GEPA logs, for the proposals whose parents have per-example validation scores. The gap is the repair rate on shown failures minus the repair rate on the parent's validation failures, reported for accepted proposals. The upper bound over all proposals sets the missing validation repair rate of every rejected proposal to zero.}
\label{tab:within-task-bounds}
\end{table}

The same pattern holds within every task (Table~\ref{tab:within-task-bounds}): the gap among accepted proposals lies between 40.8 and 61.2 pp, and the upper bound over all proposals between 10.9 and 20.5 pp.

\section{DGM Logs}
\label{app:dgm}
The Darwin G\"odel Machine edits the code of a coding agent. Each edit starts from a \emph{diagnosis}, in which a model reads the log of the parent on one evaluation task and proposes an improvement of the agent. We analyze six runs of DGM and its ablations on SWE-bench and Polyglot \citep{zhang2025dgm,jimenez2024swebench,aider2024polyglot}. The DGM archive keeps every child that compiles and can still edit code, so no edit is rejected on the basis of its score and acceptance selection does not arise. In the released code, the task of a diagnosis is sampled at random from the tasks that the parent did not resolve; on SWE-bench, the diagnosis may instead address a general problem of the agent, and we use only children whose diagnosis targets a concrete task. We call this task the shown task and compare how often the child resolves it with how often it resolves the other tasks that the parent failed. DGM's diagnosis asks for a general improvement of the agent, so a small difference between shown and unshown failures is consistent with its design.

The initial evaluation uses ten fixed tasks. We include 183 children whose shown task is in this set and whose parent failed at least three tasks in it. Of these, 174 were evaluated. We count the other nine as making no recorded repair on either set. Across all 183 children, the average repair rates are 4.37\% on shown and 5.40\% on unshown failures, a difference of \revDgmSmallGap{} pp (95\% CI [$-4.2$, $+2.1$], parents resampled within runs). Restricting the comparison to the 174 evaluated children gives $-1.08$ pp (95\% CI [$-4.41$, $2.18$]). The archive contains no independent reruns of DGM agents, so rerun noise cannot be measured for this system.

\section{AFlow Reruns}
\label{app:aflow}
AFlow searches over agent workflows, that is, programs that chain several model calls \citep{zhang2025aflow}. Its archive does not record which failures were used to modify a workflow, so only the rerun control is possible: every workflow is evaluated several times without any change. For each question and each workflow, we form all ordered pairs of runs in which the first run fails, and we count a pair as repaired when the second run succeeds. Over six tasks, a second run succeeds in 7.7\% of the cases in which the first run fails, and between 2.7\% and 24.2\% for individual tasks (Table~\ref{tab:aflow-rerun}). The pairs share questions and runs, so the counts are descriptive.

\begin{table}[t]
\centering\small
\setlength{\tabcolsep}{4pt}
\begin{tabular}{@{}lrrr@{}}
\toprule
Task & \shortstack{Failed\\pairs} & \shortstack{Repaired\\pairs} & \shortstack{Repaired\\(\%)}\\
\midrule
DROP & 15,012 & 404 & 2.7\\
GSM8K & 6,392 & 796 & 12.5\\
HotpotQA & 16,200 & 766 & 4.7\\
HumanEval & 1,308 & 316 & 24.2\\
MATH & 20,776 & 2,300 & 11.1\\
MBPP & 9,672 & 790 & 8.2\\
All tasks & 69,360 & 5,372 & 7.7\\
\bottomrule
\end{tabular}
\caption{AFlow reruns without a workflow edit. A failed pair has a failed first run, and a repaired pair also has a successful second run.}
\label{tab:aflow-rerun}
\end{table}

\section{Re-execution Experiments}
\label{app:reexec}
\begin{figure*}[t]
\centering\small
\setlength{\tabcolsep}{5pt}
\begin{tabular}{@{}p{0.31\textwidth}p{0.26\textwidth}cccc@{}}
\toprule
 & & \multicolumn{2}{c}{Recorded} & \multicolumn{2}{c}{Re-executed twice}\\
\cmidrule(lr){3-4}\cmidrule(l){5-6}
Shown example & Rule added by the edit & Parent & Child & Parent & Child\\
\midrule
``Write a Python code to find the second smallest value in a 3D array. In your response, the word \emph{somewhere} should appear less than 4 times.'' & A rule on limits for the number of occurrences of a word. & 0 & 100 & 100, 100 & 100, 100\\
\addlinespace
A request that the model declines, with the constraint that the answer contain a title in double angular brackets. & A refusal must ``still comply with any formatting requirements (such as providing a title if requested)''. & 0 & 100 & 0, 0 & 100, 100\\
\bottomrule
\end{tabular}
\caption{\textbf{Two recorded trigger repairs from the archived IFBench runs.} Scores are on a scale of 0 to 100. In the first, the unchanged parent passes the example in both re-executions, so the repair needs no edit. In the second, the parent fails in both re-executions and the child passes in both.}
\label{fig:examples}
\end{figure*}
\begin{table}[t]
\centering\small
\setlength{\tabcolsep}{4pt}
\begin{tabular}{@{}lrrrrr@{}}
\toprule
& \multicolumn{2}{c}{Archived score} & \multicolumn{3}{c}{Re-executed score}\\
\cmidrule(lr){2-3}\cmidrule(l){4-6}
Proposals (pairs) & Parent & Child & Parent & Siblings & Child\\
\midrule
\multicolumn{6}{@{}l}{\emph{IFBench} (constraints satisfied $\times$ 100)}\\
All (106) & 27.6 & 50.6 & 45.1 & 52.1 & 54.3\\
Accepted (45) & 19.8 & 73.5 & 43.5 & 54.7 & 65.6\\
Rejected (61) & 33.3 & 33.7 & 46.2 & 50.2 & 46.0\\
\midrule
\multicolumn{6}{@{}l}{\emph{AIME} (accuracy, \%)}\\
All (160) & 1.9 & -- & 18.1 & 19.1 & 20.6\\
Accepted (50) & 0.0 & -- & 32.0 & 33.5 & 42.0\\
Rejected (110) & 2.7 & -- & 11.8 & 12.6 & 10.9\\
\bottomrule
\end{tabular}
\caption{Mean scores on shown failures of the re-executed GEPA proposals. The unit is a pair: one proposal and one training example that it was shown and that its parent failed in the archive; the number of pairs is given in parentheses. \emph{Child} is the program produced by the proposal, and \emph{Siblings} are children of the same parent that were not shown the example (for AIME, up to four sampled siblings); pairs without a sibling are omitted. The re-executed parent is the unchanged parent run again. For AIME, the archive records child scores only per minibatch, and a problem counts as failed if the parent failed it in any archived minibatch, so the archived parent accuracy is slightly above zero.}
\label{tab:reexec}
\end{table}

\begin{table*}[t]
\centering\small
\setlength{\tabcolsep}{3pt}
\begin{tabular}{@{}lrrrrrr@{}}
\toprule
 & & & \multicolumn{4}{c}{Gain over the rerun parent (points) [95\% CI]}\\
\cmidrule(l){4-7}
Examples & Pairs & \shortstack{Rerun\\parent} & \shortstack{Archived edits,\\not shown} & \shortstack{Regenerated\\feedback edits} & \shortstack{Feedback-free\\edits} & \shortstack{Paraphrase\\edits}\\
\midrule
Training failures & 108 & 45.2 & $+7.0$ [$+2.4$, $+11.8$] & $+7.0$ [$+4.1$, $+10.2$] & $+5.6$ [$+1.3$, $+9.9$] & $-1.6$ [$-4.8$, $+1.2$]\\
Validation failures & 100 & 42.5 & $-1.1$ [$-4.5$, $+2.0$] & $-0.5$ [$-7.0$, $+4.8$] & $-1.7$ [$-7.3$, $+3.5$] & --\\
\bottomrule
\end{tabular}
\caption{Gain of edits over the rerun parent on IFBench, by set of examples. The Pairs column counts pairs of one parent and one example, and the rows are defined by the parent's archived outcome on the example. Training failures are examples shown to at least one child of the parent; validation failures were shown to no edit. Of 108 training pairs, 105 have an eligible sibling. Archived edits are averaged, within each pair, over the children of the parent that were not shown the example. Regenerated feedback edits and feedback-free edits are averaged over pairs of one proposal and one example (642 on training failures and 415 on validation failures), so a parent with more proposals has more weight; the regenerated feedback edits include the edit of the proposal that was shown the example. Every new edit is compared with a run of the parent from the same batch of executions. Paraphrase edits, which reword the parent's instruction without changing its content, were executed on training failures only (648 evaluations). Intervals are from resampling parents.}
\label{tab:pool}
\end{table*}

\begin{table}[t]
\centering\small
\setlength{\tabcolsep}{4pt}
\begin{tabular}{@{}lcc@{}}
\toprule
& \multicolumn{2}{c}{Reflection model}\\
\cmidrule(l){2-3}
& Qwen3-14B & GPT-4.1\\
\midrule
\multicolumn{3}{@{}l}{\emph{Shown failures} (\sqFailPairs{} pairs)}\\
Parent, first run & \multicolumn{2}{c}{\sqFirstLevel}\\
Parent, run again & \multicolumn{2}{c}{\sqRerunLevel}\\
Siblings & \sqQSibLevel & \sqGSibLevel\\
Child & \sqQChildLevel & \sqGChildLevel\\
Siblings $-$ rerun & \sqQSibGain{} [\sqQSibGainLo, \sqQSibGainHi] & \sqGSibGain{} [\sqGSibGainLo, \sqGSibGainHi]\\
Child $-$ siblings & \sqQT{} [\sqQTLo, \sqQTHi] & \sqGT{} [\sqGTLo, \sqGTHi]\\
\midrule
\multicolumn{3}{@{}l}{\emph{Shown passes} (\sqPassPairs{} pairs)}\\
Parent, run again & \multicolumn{2}{c}{\sqPassRerunLevel}\\
Siblings & \sqQPassSibLevel & \sqGPassSibLevel\\
Child & \sqQPassChildLevel & \sqGPassChildLevel\\
Siblings $-$ rerun & \sqQPassSibVsParent{} [\sqQPassSibVsParentLo, \sqQPassSibVsParentHi] & \sqGPassSibVsParent{} [\sqGPassSibVsParentLo, \sqGPassSibVsParentHi]\\
Child $-$ siblings & \sqQPass{} [\sqQPassLo, \sqQPassHi] & \sqGPass{} [\sqGPassLo, \sqGPassHi]\\
\bottomrule
\end{tabular}
\caption{Experiment with Qwen3-14B as the task model: mean scores of \sqParents{} parents and their edits on the examples of the parents' minibatches, with 95\% confidence intervals for differences (parents resampled). A pair is a minibatch and one of its examples. \emph{Child}: the six edits written from the minibatch; \emph{Siblings}: the edits written from the parent's other minibatches; \emph{rerun}: the parent run again. The rerun comparison on shown passes was made afterwards.}
\label{tab:second}
\end{table}

\begin{table}[t]
\centering\small
\setlength{\tabcolsep}{3pt}
\begin{tabular}{@{}lrrrrrr@{}}
\toprule
 & \multicolumn{3}{c}{\textbf{LiveBench-Math}} & \multicolumn{3}{c}{\textbf{PUPA}}\\
\cmidrule(lr){2-4}\cmidrule(l){5-7}
 & {\scriptsize\color{black!75}All} & {\scriptsize\color{black!75}Acc.} & {\scriptsize\color{black!75}Rej.} & {\scriptsize\color{black!75}All} & {\scriptsize\color{black!75}Acc.} & {\scriptsize\color{black!75}Rej.}\\
\midrule
Pairs & 93 & 41 & 52 & 194 & 66 & 128\\
Parent, archived & 19.9 & 19.5 & 20.2 & 59.0 & 57.8 & 59.6\\
Parent, run again & 37.7 & 49.3 & 28.6 & 79.6 & 81.1 & 78.8\\
Child, run again & 42.4 & 54.4 & 32.9 & 76.5 & 85.3 & 71.9\\
\bottomrule
\end{tabular}
\caption{Mean scores on shown failures for the re-executed proposals of the further tasks with GPT-4.1 mini, for all proposals and by archived decision. Scores are on a scale of 0 to 100. A pair is one proposal and one example of its minibatch that the parent failed in the archive; Acc.\ and Rej.\ are the accepted and the rejected proposals.}
\label{tab:further}
\end{table}

\begin{table*}[t]
\centering\small
\setlength{\tabcolsep}{4pt}
\begin{tabular}{@{}l@{\hspace{12pt}}rrr@{\hspace{12pt}}rrr@{\hspace{12pt}}rrr@{}}
\toprule
 & \multicolumn{3}{c}{\textbf{IFBench}} & \multicolumn{3}{c}{\textbf{LiveBench-Math}} & \multicolumn{3}{c}{\textbf{PUPA}}\\
\cmidrule(lr){2-4}\cmidrule(lr){5-7}\cmidrule(l){8-10}
 & {\scriptsize\color{black!75}All} & {\scriptsize\color{black!75}Accepted} & {\scriptsize\color{black!75}Rejected} & {\scriptsize\color{black!75}All} & {\scriptsize\color{black!75}Accepted} & {\scriptsize\color{black!75}Rejected} & {\scriptsize\color{black!75}All} & {\scriptsize\color{black!75}Accepted} & {\scriptsize\color{black!75}Rejected}\\
\midrule
Proposals & 83 & 29 & 54 & 65 & 24 & 41 & 160 & 55 & 105\\
\multicolumn{10}{@{}l@{}}{\rule{0pt}{2.4ex}\textbf{Against the recorded total of the parent} {\footnotesize (\% of minibatches that pass)}}\\
\quad Child & 42 & 76 & 24 & 42 & 75 & 23 & 55 & 78 & 42\\
\quad Unchanged parent & 31 & 52 & 20 & 39 & 71 & 21 & 58 & 60 & 57\\
\multicolumn{10}{@{}l@{}}{\rule{0pt}{2.4ex}\textbf{Against another run of the parent} {\footnotesize (\% of run combinations that pass)}}\\
\quad Child & 32 & 49 & 22 & 39 & 42 & 37 & 30 & 40 & 25\\
\quad Unchanged parent & 19 & 17 & 20 & 29 & 31 & 28 & 34 & 31 & 36\\
\midrule
Archived decisions that change (\%) & \multicolumn{3}{c}{32} & \multicolumn{3}{c}{45} & \multicolumn{3}{c}{37}\\
\bottomrule
\end{tabular}
\caption{Acceptance rule of GEPA applied to re-executed scores, for all proposals and by archived decision. The rule is passed if the total score on the three examples of the minibatch is strictly higher than that of the reference. Each program is run twice, giving two comparisons with the recorded total per program and four child--parent combinations per proposal. A decision changes if an accepted proposal fails, or a rejected proposal passes, when parent and child are both run again.}
\label{tab:rule}
\end{table*}

\begin{table*}[t]
\centering\small
\setlength{\tabcolsep}{4pt}
\begin{tabular}{@{}llllr@{}}
\toprule
\textbf{Experiment} & \textbf{Task model} & \textbf{Edits written by} & \textbf{Runs per program} & \textbf{Executions}\\
\midrule
IFBench & GPT-4.1 mini, $T{=}1$ & archive, GPT-4.1 mini, GPT-4.1 & parent 2, child 2, new edit 1 & 19,070\\
AIME & GPT-4.1 mini, $T{=}1$ & archive & parent 2, child 1 & \amExecutions\\
IFBench, randomized & Qwen3-14B, $T{=}0.6$ & Qwen3-14B, GPT-4.1 & parent 3, edit 1 & \sqExecutions\\
LiveBench-Math & GPT-4.1 mini, $T{=}1$ & archive & parent 2, child 2 & \lbExecutions\\
PUPA & GPT-4.1 mini, $T{=}1$ & archive & parent 2, child 2 & \puExecutions\\
\midrule
Total & & & & 33,731\\
\bottomrule
\end{tabular}
\caption{Models and executions of our experiments. $T$ is the sampling temperature of the task model, set as in the archived runs; Qwen3-14B also uses top-$p$ 0.95 and top-$k$ 20. In PUPA, the external model and the judges of the metric run at temperature 0, as in the released code. Edits from the archive are the proposals recorded by GEPA, and the other edits are written by the listed reflection model. In the randomized experiment, the first parent run provides feedback. Counts include completed screening runs and exclude 31 technical failures.}
\label{tab:settings}
\end{table*}

This appendix gives the details of the comparisons in Section~\ref{sec:data} and the values underlying Table~\ref{tab:summary} and Figures~\ref{fig:tasks} and~\ref{fig:edit}. It describes the programs and their execution, the comparisons and their intervals, and then each analysis in the order of Section~\ref{sec:results}; the last three paragraphs cover AIME, the second task model, and the further tasks.

\paragraph{Programs and execution.}
The three IFBench runs with GPT-4.1 mini (GEPA; GEPA+Merge, which also combines two programs into one; and an ablation that always selects the best candidate as the parent) contain 86 proposals. We exclude three proposals whose parent was produced by a merge step and cannot be fully rebuilt from the logs, which leaves \reProposals{} proposals from \reParents{} parents; \reSiblingParents{} parents have at least two proposals. A child is its parent with the instruction of one module replaced by the proposed instruction. The IFBench setup of GEPA has 150 training and 300 validation examples taken from the training file of the benchmark, and the test set is not used.

Table~\ref{tab:settings} lists the models and the executions of all experiments. Model calls are made through the OpenRouter API and cost about USD 114 in total. No hyperparameters were tuned: the sampling settings follow the archived runs, with an output limit of 16,384 tokens. Programs are executed in the input and output format of DSPy \citep{khattab2024dspy}, the framework in which the programs of GEPA are written, in the version distributed with GEPA (2.6.23), and the final response is scored with the grader of the benchmark. Calls are sent to \texttt{openai/gpt-4.1-mini}; the archived runs used the dated snapshot \texttt{gpt-4.1-mini-2025-04-14}, so the model that the provider serves now may differ from the one used in the archived runs.

\paragraph{Comparisons and intervals.}
The main comparison is that of a child with its siblings (Section~\ref{sec:targeted}). Its unit is a pair of one proposal and one training example that the proposal was shown and that its parent failed in the archive. For each pair, we take the mean re-executed score of the child and subtract the mean re-executed score of the siblings that were not shown the example, so the difficulty of the example cancels. We average over the \reCells{} pairs that have at least one such sibling; they involve \rvItems{} distinct examples (Table~\ref{tab:reexec}). Pairs of the same parent are not independent, so confidence intervals are percentile intervals from 10,000 bootstrap samples of parents, in which all pairs of a sampled parent are retained together. Because the same example can occur under several parents, we also made a stricter check afterwards, in which the \rvItems{} training examples are resampled together with the parents. The interval then becomes [\twSibLo, \twSibHi] for the gain of siblings over the rerun parent (\reGeneric{} points), [\twFfLo, \twFfHi] for the gain of feedback-free edits (5.6 points), [\twArchTLo, \twArchTHi] for the difference between child and siblings for the archived edits (\reT{} points), and [\twRiseLo, \twRiseHi] for the rise of the parent between a failed re-execution and its other re-execution (\wdRerun{} points). Only the last interval excludes zero.

The following comparisons were specified before the executions were run: (i) child against siblings on shown failures, for the archived edits and for the six new edits with each reflection model; (ii) the same comparison on shown examples that the parent passed, for the archived edits and for two GPT-4.1 edits per proposal; (iii) feedback-free edits against the rerun parent and against their feedback edits; (iv) paraphrase edits against the rerun parent; and (v) the repair gap over all proposals. All other comparisons were made afterwards on the same executions. Differences are computed from unrounded scores and can therefore differ by 0.1 from the differences between the rounded scores in the tables.

\paragraph{Recorded and re-executed scores.}
Section~\ref{sec:rerun} compares re-executed scores with the scores recorded in the archive. The two differ in three respects. First, the provider may have changed the model that it serves. Three IFBench parents that we re-executed on the full validation set scored within about one point of their archived validation scores, so any general shift is small. Second, GEPA does not reflect on a minibatch that the parent passes completely. A minibatch therefore enters the archive only if the parent failed one of its examples in that particular run, which favors examples on which the parent failed by chance; a re-execution is not selected in this way. This explains why the rise relative to the archive (\reRerun{} points) exceeds the rise between two re-executions (\wdRerun{} points). Third, the archived runs cached model calls, that is, they reused the stored output when the same call occurred again. A child that edits only the second module reused the first-module output of its parent, including the output that led to the failure, whereas re-execution generates new outputs in both modules. Archived and re-executed child scores are therefore not directly comparable, and the main text compares the re-executed child with the recorded and the rerun parent.

\paragraph{Cases of Figure~\ref{fig:overview}C.}
The decomposition in Figure~\ref{fig:overview}C uses re-executed scores only and was made afterwards. It is computed on the \wdCases{} cases in which one of the two re-executions of a parent fails an example shown to one of its children and the parent has a child that was not shown the example. On these cases, the failed run scores \wdFailed, the other run of the parent \wdOther, the siblings \wdSibLevel, and the children that were shown the example \wdChild. The three parts of the figure are the differences between neighboring scores: \wdRerun{} points for the other run of the parent (95\% CI [\wdRerunLo, \wdRerunHi]), \wdSib{} for the siblings over that run ([\wdSibLo, \wdSibHi]), and \wdT{} for the children over the siblings ([\wdTLo, \wdTHi]). The share of the rerun in the gain of the children, \wdShare\%, has an interval of [\shIfmLo, \shIfmHi]. These cases are selected on a failed re-execution, whereas the pairs of the main comparison are selected on an archived failure, so the parts differ from the estimates for those pairs.

\paragraph{Acceptance rule under re-execution.}
We apply the acceptance rule to the \reProposals{} IFBench proposals with the re-executed scores of parent and child. Each of the two runs of the child is compared with each of the two runs of the parent, which gives four combinations of runs per proposal (Table~\ref{tab:rule}). Accepted proposals pass in \plAcc\% of these combinations and rejected proposals in \plRej\%, so \grChangedFresh\% of the archived decisions change. One run of the unchanged parent exceeds its other run in \plParent\% of the cases. With the archived score of the parent as the reference, re-executed accepted children pass in \rvGateAcc\% of the cases (95\% CI [\rvGateAccLo, \rvGateAccHi]), and the rerun parent itself exceeds its archived score in \rnParentAcc\% of the cases on the same minibatches ([\rnParentAccLo, \rnParentAccHi]). Over all proposals, the two shares are \rnAllChild\% ([\rnAllChildLo, \rnAllChildHi]) and \rnAllParent\% ([\rnAllParentLo, \rnAllParentHi]). Under re-execution, the repair gap of Equation~\ref{eq:observed_contrast} over all proposals, with five archived validation failures of each parent as the comparison set, is \reFreshAllD{} pp (95\% CI [\reFreshAllDLo, \reFreshAllDHi]).

\paragraph{Edits that did not see the failure.}
Table~\ref{tab:pool} gives the gains of Section~\ref{sec:reexec} by set of examples. For each proposal, we query the reflection model of the archived runs (GPT-4.1 mini, temperature 1) once with each of two prompts. The feedback prompt is the released prompt with which GEPA asks the reflection model for a new instruction, filled with the archived inputs of the proposal; an edit written from it is a \emph{feedback edit}. The feedback-free prompt keeps the same wording and replaces the examples with one sentence that describes the inputs and outputs of the module (the task sentence):
\begin{quote}\small
I provided an assistant with the following instructions to perform a task for me: [the parent's current instruction]. [Task sentence.] Your task is to write a new instruction for the assistant. Infer a detailed task description about the task I wish to solve with the assistant. Identify all niche and domain specific factual information about the task and include it in the instruction, as a lot of it may not be available to the assistant in the future. Provide the new instructions within {\fontencoding{OT1}\fontfamily{cmtt}\selectfont\char96{}\char96{}\char96{}} blocks.
\end{quote}
The task sentence for the first module is ``The assistant receives a user query that may contain explicit instructions about the form or content of the answer, and it must write a response that follows every such instruction''; for the second module, it adds that the assistant also receives a draft response and must produce the final response. On the \ffTransferCells{} pairs of a proposal and a failure that neither of its two edits saw, the feedback edit scores \ffTransfer{} points above its feedback-free edit (95\% CI [\ffTransferLo, \ffTransferHi]). A feedback-free edit written from a prompt without the task sentence differs from the rerun parent by \nsDiff{} points ([\nsDiffLo, \nsDiffHi]), so the contribution of this sentence to the gain is not resolved.

For the paraphrase edits, the same reflection model is queried six times per parent, three times for each module, with a prompt that asks only for a rewording:
\begin{quote}\small
I provided an assistant with the following instructions to perform a task for me: [the parent's current instruction]. Your task is to rewrite these instructions in different words. Keep the meaning exactly the same: do not add, remove, or change any requirement, and do not add examples or advice. Provide the new instructions within {\fontencoding{OT1}\fontfamily{cmtt}\selectfont\char96{}\char96{}\char96{}} blocks.
\end{quote}
The gain of edits that did not see a failure appears on training failures and not on validation failures, although the rerun parent scores similarly on the two sets (\ncFailParent{} and \ncValParent). We examined two explanations, and neither accounts for the difference. First, the sets contain different types of constraints: \poolCombTrainShare\% of the training failures and \poolCombValShare\% of the validation failures contain a constraint of the combination category of the benchmark, such as repeating the request before answering, but the difference remains within this category (\poolCombTrain{} points on training failures and \poolCombVal{} points on validation failures). Second, later parents are selected by their validation scores, but the difference is also present for the seed program, which was not selected: its archived edits gain \rvSeedTrain{} points on training failures that they were not shown and \rvSeedVal{} points on validation failures.

\paragraph{Child and siblings.}
For the archived edits, the difference between child and siblings on shown failures is \reT{} points (95\% CI [\reTLo, \reTHi]). A single edit per minibatch gives an unstable estimate: when each proposal is regenerated once from its archived inputs, the difference is \ffTarget{} points ([\ffTargetLo, \ffTargetHi]). We therefore generate six further edits for every proposal with each reflection model and compare the mean score of the six edits of a proposal with the mean score of the edits of its siblings.

With GPT-4.1 mini as the reflection model, the difference is \rpT{} points ([\rpTLo, \rpTHi]); an effect of about \rpMde{} points would be detected with 80\% power. With GPT-4.1, the difference is \srT{} points ([\srTLo, \srTHi]), which counts as detected under the criterion fixed before execution, that is, a 95\% interval that excludes zero. The children score \srChildGain{} points above the rerun parent and the siblings \srSibGain{} points, so a fraction of \rnShare{} of the gain of the child goes together with having the failure in the minibatch. This result is not robust: resampling examples together with parents gives an interval of [\rvBothLo, \rvBothHi].

On shown examples that the parent passed, the difference between child and siblings is \rePres{} points for the archived edits ([\rePresLo, \rePresHi]) and \ppT{} points for the GPT-4.1 edits ([\ppTLo, \ppTHi]). The unchanged parent scores 91.8 on these examples, which leaves little room for gains.

Among accepted proposals, the child scores 10.9 points above its siblings on shown failures, and among rejected proposals 4.2 points below them (Table~\ref{tab:reexec}). These differences are not estimates of targeted repair, because the acceptance rule selects on the score of the child on the same examples.

\paragraph{Two examples.}
Figure~\ref{fig:examples} shows two recorded trigger repairs, chosen by hand as illustrations. In the first, the parent passes the example in both re-executions, as do seven of its nine siblings that were not shown the example, although the edit did add a rule that concerns the failed constraint. In the second, the parent fails in both re-executions and the child that was shown the failure passes in both; the edit added a rule that a refusal must still follow the requested format, and two of the four siblings also pass in both runs.

\paragraph{AIME.}
The archived AIME run contains \amProposals{} proposals (\amAccepted{} accepted) from \amParents{} parents. We treat a training problem as failed by a parent if the parent answered it incorrectly in any archived minibatch, which gives \amPairs{} pairs of a parent and a problem. For each pair, we execute the parent twice, each child that was shown the problem once, and up to four siblings that were not shown it, taken in a random order fixed in advance. Problems that the parent passed, validation problems, and feedback-free edits are not executed for AIME. Since a problem can be shown to several children, this gives \amCells{} pairs of a proposal and a problem, on which Table~\ref{tab:reexec} reports accuracies. The difference between child and siblings is \amT{} points (95\% CI [\amTLo, \amTHi]).

\paragraph{Second task model.}
We used \texttt{qwen/qwen3-14b}, from the same family as the archived Qwen3-8B, with the sampling settings in Table~\ref{tab:settings}. We randomly ordered the 30 distinct seed programs and accepted children in the three Qwen3-8B IFBench runs and used \sqParents{} as parents. For each parent we randomly ordered the 150 training examples and grouped successfully parsed first runs into consecutive triples. We kept the first three triples with at least one failure each, yielding \sqMinibatches{} minibatches with \sqFailPairs{} failures and \sqPassPairs{} passes. The module being edited alternated between minibatches. Given its instruction and the three inputs, outputs, and feedback in GEPA's reflection prompt, Qwen3-14B and GPT-4.1 each wrote six edits. We evaluated every child once and its parent twice more on the parent's nine examples.

The \sqExecutions{} executions comprise 1,815 initial runs and 9,576 subsequent evaluations of children and parents. In the latter, 159 unparseable outputs (\sqParseShare\%) scored zero. We specified the design and comparisons before the first request. We subsequently enabled reasoning because the provider returned it despite the setting, reduced the number of minibatches per parent from four to three for cost, and limited remaining first-run requests to the first 36 positions after an interruption.

Table~\ref{tab:second} gives the mean scores, where a pair is a minibatch and one of its three examples. On the shown failures, the parent scores \sqRise{} points higher when it is run again than in its first run (95\% CI [\sqRiseLo, \sqRiseHi]). As in the archive, minibatches without a failure in the first run are skipped, so this rise also contains the selection described above. Between the two further runs of the parent, in the \sqBetweenCases{} cases in which one run fails an example, the other run scores \sqBetween{} points higher ([\sqBetweenLo, \sqBetweenHi]). Under the acceptance rule, a further run of the unchanged parent passes on \sqRuleParent\% of the minibatches ([\sqRuleParentLo, \sqRuleParentHi]), and the edits written from the minibatch pass in \sqQRuleChild\% ([\sqQRuleChildLo, \sqQRuleChildHi]) and \sqGRuleChild\% ([\sqGRuleChildLo, \sqGRuleChildHi]) of their executions.

The main comparison is the difference between child and siblings on the shown failures, where the siblings are the edits written from the other minibatches of the same parent. It is \sqQT{} point with Qwen3-14B as the reflection model ([\sqQTLo, \sqQTHi]) and \sqGT{} points with GPT-4.1 ([\sqGTLo, \sqGTHi]). The two estimates with GPT-4.1 as the reflection model, from this experiment and from the first task model, differ by \rtExpDiff{} points ([\rtExpDiffLo, \rtExpDiffHi], parents resampled independently in the two experiments). The experiments differ in the task model, the parents, and the minibatches, so we cannot determine which of these accounts for the difference.

\paragraph{Further tasks.}
For PUPA and LiveBench-Math, we re-execute the archived proposals of the runs with GPT-4.1 mini without generating new edits (Tables~\ref{tab:further} and~\ref{tab:rule}). PUPA has \puProposals{} proposals (\puAccepted{} accepted) from \puParents{} parents in three runs. LiveBench-Math has 68 proposals in two runs, of which we use \lbProposals{} (\lbAccepted{} accepted) from \lbParents{} parents; three proposals with incomplete or inconsistent logs are excluded. Every parent is executed twice on the examples shown to its children, and every child twice on its own minibatch. In PUPA, the task model rewrites a user query into a request to an external model that omits personal information, and it writes the final response from the answer of that model; as in the released code, the external model and the judges of the metric run at temperature 0. For LiveBench-Math, the released scorer reproduces the archived score for 198 of 204 archived answers of the parents and scores the other six as correct where the archive scored them as incorrect. Comparisons with archived scores therefore slightly favor the re-execution, and comparisons between re-executions are not affected. The design and the comparisons were specified in writing before the first request.

On the failures shown in the archive, the rerun parent scores \lbArchRise{} points above the archived score on LiveBench-Math (95\% CI [\lbArchRiseLo, \lbArchRiseHi]) and \puArchRise{} points on PUPA ([\puArchRiseLo, \puArchRiseHi]). When parent and child are both run again, \lbChanged\% and \puChanged\% of the archived decisions change. The share of the rerun in the gain of the children has intervals of [\shLbLo, \shLbHi]\% for LiveBench-Math and [\shPuLo, \shPuHi]\% for PUPA. Rounding parent scores to feedback precision would turn 12 of 900 comparisons from ties into passes across seven proposals. Against the recorded parent, the child and rerun parent pass in 55 and 51 of 130 comparisons on LiveBench-Math and in 175 and 186 of 320 on PUPA. The estimated child-minus-parent differences are $+3.08$ pp (95\% CI [$-7.14$, $9.20$]) and $-3.44$ pp ([$-12.66$, $13.53$]), respectively.

The rerun rows of Table~\ref{tab:summary} use cases in which one of two re-executions of a parent scores below the maximum on an example shown to one of its children: \wdCases{} cases for IFBench with GPT-4.1 mini (also requiring a sibling that had not seen the example), 221 for the Qwen3-14B experiment, in which the children are the edits written by Qwen3-14B, 189 for AIME, \lbCases{} for LiveBench-Math, and \puCases{} for PUPA. This comparison was specified in advance for the two further tasks and made afterwards for the other tasks.

\section{Reporting Practices in Prior Work}
\label{app:literature}
Table~\ref{tab:literature} covers \litPapers{} papers on reflective self-improvement of prompts, programs, or agents: the systems studied here, the optimizers they build on, and recent work on acceptance and evaluation of self-improvement. The set is not exhaustive. For each paper, the table records five reporting items from its experiments, analysis, and appendix. A dash means that the item was not found in the text.

\begin{table*}[t]
\centering\small
\setlength{\tabcolsep}{3pt}
\begin{tabular}{@{}lccccc@{}}
\toprule
Paper & \shortstack{Support for\\learning claim} & \shortstack{Unchanged\\rerun} & \shortstack{Feedback-\\free edit} & \shortstack{Rejected\\outcomes} & \shortstack{Trigger\\repair}\\
\midrule
GEPA \citep{agrawal2025gepa} & examples & -- & -- & -- & --\\
DGM \citep{zhang2025dgm} & -- & -- & -- & (\checkmark) & --\\
Hyperagents \citep{zhang2026hyperagents} & examples & (\checkmark) & -- & -- & --\\
AFlow \citep{zhang2025aflow} & examples & (\checkmark) & -- & (\checkmark) & --\\
ADAS \citep{hu2025adas} & -- & \checkmark & -- & n/a & --\\
SICA \citep{robeyns2025sica} & -- & -- & -- & (\checkmark) & --\\
Reflexion \citep{shinn2023reflexion} & counts & \checkmark & \checkmark & n/a & retry\\
ExpeL \citep{zhao2024expel} & examples & -- & (\checkmark) & -- & retry\\
ProTeGi \citep{pryzant2023protegi} & examples & -- & \checkmark & -- & --\\
TextGrad \citep{yuksekgonul2024textgrad} & examples & -- & -- & -- & --\\
OPRO \citep{yang2024opro} & -- & -- & \checkmark & (\checkmark) & --\\
Promptbreeder \citep{fernando2024promptbreeder} & -- & -- & \checkmark & (\checkmark) & --\\
EvoPrompt \citep{guo2024evoprompt} & -- & -- & \checkmark & -- & --\\
MIPROv2 \citep{opsahlong2024mipro} & -- & -- & -- & (\checkmark) & --\\
StraGo \citep{wu2024strago} & counts & -- & \checkmark & -- & --\\
AdaGEPA \citep{chen2026adagepa} & scores & -- & -- & (\checkmark) & --\\
STEVE \citep{xu2026steve} & examples & -- & \checkmark & -- & --\\
Contrastive Reflection \citep{koh2026contrastive} & counts & -- & -- & \checkmark & --\\
APEX \citep{wang2026apex} & examples & -- & -- & -- & --\\
PACE \citep{shawn2026pace} & -- & -- & -- & (\checkmark) & --\\
Mendel G\"odel Machine \citep{liu2026mgm} & examples & -- & -- & (\checkmark) & --\\
EvoPathBench \citep{lin2026evopathbench} & critical & \checkmark & -- & \checkmark & --\\
Self-Healing Harness \citep{selfhealing2026} & counts & \checkmark & -- & \checkmark & all\\
Failures to Text Policies \citep{gepaunreliable2026} & critical & -- & (\checkmark) & \checkmark & --\\
When Is Enough Enough? \citep{yin2026enough} & -- & -- & -- & -- & --\\
Textual Gradients \citep{melcer2025textualgradients} & critical & (\checkmark) & \checkmark & -- & --\\
HarnessFix \citep{chen2026harnessfix} & scores & -- & -- & -- & --\\
Repair or Resample? \citep{luan2026repairresample} & critical & \checkmark & \checkmark & n/a & retry\\
Reflector Evidence \citep{zhou2026reflectorsee} & critical & \checkmark & \checkmark & (\checkmark) & --\\
Winner's Curse \citep{hu2026winnerscurse} & critical & \checkmark & -- & \checkmark & --\\
\bottomrule
\end{tabular}
\caption{Reporting items in \litPapers{} papers. \emph{Support for learning claim}: for papers that describe their system as learning from or fixing its failures, the most specific evidence offered: per-example counts of repaired errors (counts), examples or case studies (examples), or scores alone (scores); critical marks papers that test such claims, and a dash marks papers that make none. \emph{Unchanged rerun}: the paper describes re-executing or repeatedly evaluating the same system without an edit; (\checkmark) marks repeated evaluations that are reported only as averages or whose number is not stated; repeating the whole optimization with new seeds does not count, nor does a general statement that reported scores are means over several runs. \emph{Feedback-free edit}: a rewriting or resampling baseline that receives no failures or examples, whether an arm of the paper's own method or a separate feedback-free optimizer; (\checkmark) marks an ablation that removes only part of the feedback. \emph{Rejected outcomes}: scores of candidates that the method rejected; (\checkmark) marks counts only or scores not identified as rejected; n/a means there is no rejection step. \emph{Trigger repair}: repair of the failures shown to the edit, reported for rejected as well as accepted proposals of a method with an acceptance rule (all) or as a repair rate in retries of the same task without such a rule (retry).}
\label{tab:literature}
\end{table*}

Of the 30 papers, 15 describe their system as learning from or fixing its failures. Four of them support this claim with per-example counts of repaired errors, nine with examples, and two with scores alone; in seven of the nine, the examples come from the best, final, or successful candidates. Among these 15 papers, two rerun or repeatedly evaluate the unchanged system and two more do so in part; four include a feedback-free edit and one an ablation that removes part of the feedback; one reports trigger repair for rejected as well as accepted proposals and two report repair rates for retries of the same task. Among all 30 papers, seven rerun or repeatedly evaluate the unchanged system and three more do so in part. Ten include a feedback-free edit and two an ablation that removes part of the feedback. Five report scores of rejected candidates. One reports trigger repair for rejected as well as accepted proposals of a method with an acceptance rule, and three report repair rates for retries of the same task. Trigger repair enters these systems in two ways. Four of the methods accept an edit only if it improves the examples that triggered it (GEPA, AdaGEPA, STEVE, and Self-Healing Harness), and examples of learning are drawn from accepted candidates.

\end{document}